\documentclass[draft]{agujournal2019}
\usepackage{url} 
\usepackage[inline]{trackchanges} 
\usepackage{soul}
\draftfalse

\journalname{Geophysical Research Letters}

\begin{document}
\nolinenumbers
\let\linenumbers\nolinenumbers

%
%


\title{Weighting Method of Ensemble Experiments in Forecasting Aviation Turbulence}

%
%




\authors{Haoming Chen\affil{1},  Xiaoming Shi\affil{1}, }

\affiliation{1}{Division of Environment and Sustainability, Hong Kong University of Science and Technology,
Hong Kong, China}







\begin{keypoints}
\item A convection-permitting model is used to generate ensemble forecast.
\item Neighborhood verification is applied with a round cell in forecasting turbulence.
\item A new weighting method is developed to generate aviation turbulence forecast and it has better performance than traditional unweighted average and limitations from environmental conditions.
\end{keypoints}

%
%

%
%


\begin{abstract}
A new post-processing method based on an ensemble including model-physics perturbations coupled with initial conditions is evaluated against in situ energy dissipation rate (EDR) observations from commercial aircraft near Hong Kong. Under a 3-km resolution mesh, neighbourhood verification is applied with a round coarse cell centered on the aircraft. After extracting the data, a weighted average of EDR is provided from the ensemble. The weights are generated from the Multi-scale structure similarity (MSSIM) between the brightness temperature from the satellite and experiments. It has better performance in providing EDR values and probabilities of turbulence along the route than the elite strategy and unweighted average. However, it still has limitations due to environmental conditions.
\end{abstract}

\section*{Plain Language Summary}
We used model-physics perturbations coupled with initial conditions to generate an ensemble. Under this high-resolution mesh, extracting turbulence on the space neighbourhoods rather than at the grid scale is discussed. A round coarse cell is better than a square cell. A new weighting method is derived from comparing the satellite and experiments in brightness temperature. It performs better than selecting one member and unweighted average. With these post-processing methods, a forecast for EDR value or probability of turbulence can be provided along the route.

%
%

\section{Introduction}
High-resolution convective-scale models have become the major components in predicting aviation turbulence. However, there are uncertainties in the simulation of atmospheric processes, such as the selections of parameterizations in convection and microphysics \cite{chenPredictingConvectivelyInduced2023}.
So, a single deterministic forecast is unavoidably accompanied by uncertainty since it can only represent one of the different potential weather conditions. Therefore, how to generate ensemble experiments and apply post-processing to the experiments to forecast the turbulence is important.

Graphical Turbulence Guidance system (GTG), a product which utilizes numerous turbulence diagnostics to generate EDR, has been developed and updated based on numerical weather prediction , and it works better than single quantity to forecast the turbulence \cite{sharmanPredictionEnergyDissipation2017}. In our previous studies, we have developed a new method \cite{chenPredictingConvectivelyInduced2023} to calculate the EDR and the new method is thought to be a better method and can interpret different physical mechanisms, so we only applied EDR in our results. In previous research, a model physics-based ensemble can provide uncertainties in the gray zone, but the results are insufficient to generate a probabilistic forecast. More uncertainties are necessary to be added to provide sufficient spread in short-term forecasts.

Some post-processing methods for ensemble forecasts have been developed in aviation turbulence. \citeA{leeEvaluationMultimodelBasedEnsemble2020} thinks a weighted average has almost the same performance as an unweighted average. However, it was applied in coarse resolution, while popular models always have convection-permitting resolution, so it should be recalculated. 

As for specific weighting methods, \citeA{kimCombinedWindsTurbulence2015} used area under curve (AUC) to calculated weights. While this method focuses on statistics and lacks consideration for large-scale weather conditions. \citeA{sharmanIntegratedApproachMid2006} used a weight contained false alarm rate (FAR) and probability of detection (POD). Essentially, it still focuses on the route. These two methods are applied in different diagnostics while the environmental conditions are the same. \citeA{raynaudApplicationBayesianWeighting2015} used Bayesian filtering to generate likelihood probabilities and the weights in forecasting precipitation. However, it included many different types of observations from the ground. In addition, it is not appropriate to compare some observation data under coarse resolution mesh, such as ERA5, with our high-resolution data. Moreover, pointwise comparison still needs more consideration for large-scale weather conditions.

Based on these issues, we have developed a new weighting method. It is based on the comparison of satellite and simulation results. Multi scale structure similarity (MSSIM) is a parameter that measures the similarity between two images at multiple scales. It will be close to 1 if the results have higher similarity. After some mapping, the weights are directly obtained from MSSIM.

\citeA{munoz-esparzaLowLevelTurbulenceForecasting2018} indicated skilled pointwise forecasts are not expected from NWP, especially in our high-resolution mesh. So neighbourhood verification \cite{ebertNeighborhoodVerificationStrategy2009} seems to be an attractive method to evaluate the skill of the forecast. \citeA{chenPredictingConvectivelyInduced2023} has applied a simple square coarse cell to include the neighbourhood verification. Although \citeA{munoz-esparzaLowLevelTurbulenceForecasting2018} indicated that the shape of coarse cells has little impact, it is still worth testing the shape in aviation turbulence. Finally, the coarse cell used to verify precipitation is pre-divided. However, airplanes should be used as observation points for aviation turbulence, and results near airplanes should be selected for neighbourhood verification.

This research used the Model for Prediction Across Scales (MPAS) to generate initial conditions coupled with model-physics perturbations ensemble for 10 cases. Section 2 will show the details of these cases and the methods to calculate the EDR. The method to calculate weights will also be shown in section 2. By showing a few typical cases, it can be found that variations in initial conditions alter the structure and horizontal distribution of convection and thus affect the spatial distribution and intensity of turbulence. Section 3.1 will show these. In section 3.2, we compare the skills from unweighted average, weighted average and single best member in predicting the turbulence. The weighted average results perform better on both ROC curves and probabilistic forecasts. Moreover, we discussed the neighbourhood verification in section 3.2. Section 4 summarizes and discusses this method.

\section{Models and Methods}
\subsection{MPAS Setup}
The MPAS version 7 is used in this study for regionally convection-permitting simulations. It is characterized by a non-hydrostatic dynamical core using unstructured Voronoi meshes and C-grid discretization \cite{skamarockMultiscaleNonhydrostaticAtmospheric2012}. The global variable-resolution mesh can have finer resolutions in areas of interest. In this research, the resolution of the mesh (see supplementary) is 3\,km near Hong Kong and it increases to 60\,km gradually in other regions.

This study focuses on ten severe CIT incidents reported near Hong Kong. Table \ref{t1} lists the time, altitudes, and objective observations, in-situ EDR \cite{takacsUsingSituEddy2005} for those cases. They have different stages and altitudes so that we can check the performance of the post-processing methods thoroughly.

\begin{table}[!h]
    \caption{Time (UTC), altitude, flight stage, and maximum turbulence intensity of the ten CIT cases.}\label{t1}
    \centering
      \begin{center}
    \begin{tabular}{ccccc}
    \hline\hline
    Case&Time&Altitude (m)&Stage&Max EDR ($\mathrm{m^{2/3} s^{-1}}$)@Time\\
\hline
     1&2020-05-21&10000&cruising&0.465@01:49\\
     2&2020-05-25&6850&landing/taking off&0.451@07:08\\
     3&2020-05-30&4500&landing/taking off&0.453@03:45\\
     4&2020-06-08&4500&landing/taking off&0.493@04:24\\
     5&2020-07-30&4500&landing/taking off&0.474@14:56\\
     6&2020-08-26&6600&cruising&0.687@13:27\\
     7&2021-06-27&3900&landing/taking off&0.516@23:48\\
     8&2021-07-19&850&landing/taking off&0.616@22:24\\
     9&2022-07-02&213&landing/taking off&0.486@13:55\\
     10&2022-08-10&10680&cruising&0.451@05:04\\
    \hline
    \end{tabular}
   \end{center}
    \end{table}

We used the initial conditions coupled with model-physics perturbations to generate a forecast since \citeA{porsonExtremeRainfallSensitivity2019} shows initial perturbations dominate the influence up to T+24h, and this duration can cover our forecast. The ten initial conditions are based on the European Centre for Medium-Range Weather Forecast (ECMWF) fifth-generation reanalysis (ERA5) data at a 0.25$^{\circ}$ horizontal grid spacing and 37 vertical levels \cite{bellERA5GlobalReanalysis2021}. The initialization time of our simulations is approximately 12 hours before the occurrence of the incident. The MPAS has a vertical profile consisting of 55 layers. 

There are three model physics-based ensembles. The ``Base'' experiment uses the Grell-Freitas (GF) convection parameterization, which is modified to work across grid spacings from mesoscale to convective scales \cite{grellScaleAerosolAware2014}, the MPAS microphysics suite, which uses the Thompson scheme \cite{thompsonExplicitForecastsWinter2008} for grid cells smaller than 10\,km and the WSM6 scheme \cite{hongWRFSingleMoment2006} for other cells,  the planetary boundary layer scheme suite, which uses the YSU \cite{hongNewStableBoundarylayer2010} at the coarser resolution and the MYNN  \cite{nakanishiDevelopmentImprovedTurbulence2009} at the finer resolution. The Noah land surface scheme \cite{chenCouplingAdvancedLand2001}, and the RRTMG short and longwave radiation schemes \cite{mlawerRadiativeTransferInhomogeneous1997, iaconoImpactImprovedLongwave2000} are used in all simulations. And ``NoCU'' turns off the convection parameterization, and ``NoML'' turns off the Monotonic limiter. These two options have a significant influence on the convection as well as the turbulence.

\subsection{Calculation of Eddy Dissipation Rate (EDR)}
A new method to estimate EDR based on convection-permitting model output and subfilter-scale reconstruction has been developed by \citeA{chenPredictingConvectivelyInduced2023}. It has been proven to be more effective in capturing turbulence than other methods. This method separates subfilter scales into resolvable subfilter scales (RSFS) and subgrid scales (SGS). The RSFS components have much more energy than the SGS component. Thus, we compute the RSFS part only. Following \cite{chowExplicitFilteringReconstruction2005}, the reconstructed RSFS velocity
\begin{equation}\label{e5}
\widetilde{u}_{i}^{*}=\overline{\widetilde{u}}_{i}+(I-G)\overline{\widetilde{u}}_{i}+(I-G)(I-G)\overline{\widetilde{u}}_{i} + \cdots
\end{equation}
where the overline denotes the filter, the tilde denotes discretization, $\overline{\widetilde{u}}_{i}$ is, therefore, the grid variable from MPAS, $I$ is the identity operator, and $G$ is the filter. In this study, the filter is a top-hat filter applied to all three dimensions. Keeping $\overline{\widetilde{u}}_{i}$ is the zero-order reconstruction and is what we adopted. Including more terms on the right side of Eq.~\ref{e5} generates higher-order reconstruction, which is not used in this study because it may occasionally generate negative turbulent kinectic energy (TKE).

After obtaining RSFS velocities, the RSFS TKE is
\begin{equation}\label{e7}
\mathrm{TKE}=\frac12 \left ( \overline{\widetilde{u}_i^*\widetilde{u}_i^*}-\overline{\widetilde{u}}_i^*\overline{\widetilde{u}}_i^* \right )
\end{equation}
And assuming the turbulence is in the inertial subrange, the EDR is the following \cite{schumannSubgridLengthscalesLargeeddy1991},
\begin{equation}\label{e9}
\varepsilon ^{1/3}=\left (\mathrm{TKE}^{3/2}/L \right )^{1/3}
\end{equation}
where $L=(\lambda \Delta x\Delta y\Delta z)^{1/3}$ is the scale of the turbulence, $\Delta x$, $\Delta y$ and $\Delta z$ are grid spacings. In our calculations, we interpolated MPAS data from the unstructured grid to $0.04^{\circ}\times0.04^{\circ}$ latitude-longitude grid before using the above equations. Therefore, $\Delta x$ and $\Delta y$ are approximately 0.8\,km for the region near Hawaii Islands. $\Delta z$ is 500\,m. $\lambda$ is the length scale of the turbulent eddies, and we selected $\lambda=8$ for our calculation because the cutoff wavelength is 2$\Delta$x and this value can provide best results. However, in principle, one could adjust this factor $\lambda$ to calibrate EDR estimation for the operational forecast.

\subsection{Weighting}

Firstly, the brightness temperature data one hour before the case was provided by the Himari-8 satellite. Extract the corresponding time point data in the experiments and use the RTTOV model to reconstruct the brightness temperature. Based on the case's location, select an area of approximately $400\mathrm{\,km}\times400\mathrm{\,km}$ to encompass the main convection systems in the area as much as possible. Calculate the MSSSIM between satellite and experiments while taking the average across the ten bands. MSSSIM is a value from 0 to 1. We mapped it to a value between 0 and 10 and subsequently took the e-exponential, which was done to give higher weight to the best members.

Though some parameters can be selected differently in this method, their sensitivity, such as the region for comparison and the power factors in the calculation of MSSSIM, have limited influences on the values of the MSSSIM. The orders of magnitudes are approximately the same.

\begin{equation}\label{e11}
f:MSSSIM_{i}\to X_{i} \in [0,10]
\end{equation}

\begin{equation}\label{e12}
W_{i} = \frac{\exp(X_{i})}{\sum_{k=1 }^N \exp(X_{k})} 
\end{equation}

\section{Results}

\subsection{Spread of the ensemble}

The uncertainties generated by the initial perturbations can provide sufficient spread to predict some cases that we previously found difficult, such as Case 4 in the table. None of our previous ensemble members of physical options captured turbulence near the route, and positions of the convection are further north relative to the observations in all members. Figure 1c shows that the fifth initial condition in the new large ensemble has a closer position of the convection convective to the observation Fig. 1a than a poor member, Base 01 in Fig. 1(b).
Also, as a result, the spatial distribution of EDR in member NoML05 in Fig. 1c is closer to the route. Meanwhile, Figure 1d shows that the other members, Base05 and NoCU05, with the fifth initial condition, also have significantly higher MSSSIM. However, their turbulence is not as strong as that of NoML05, which also shows the importance of the ensemble of physical options. 

\begin{figure}[!h]
\centerline{\includegraphics[width=0.7\textwidth]{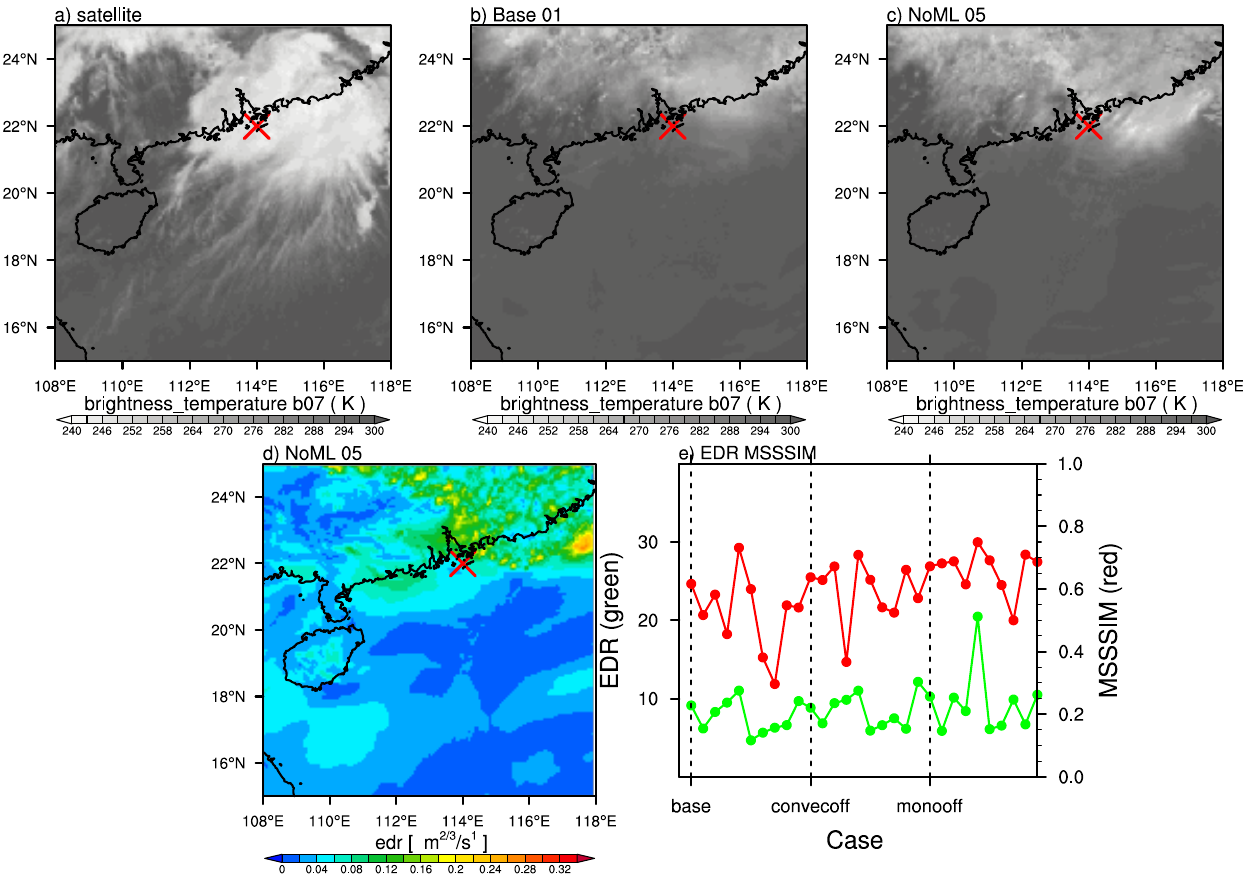}}
\caption{Spatial distribution of brightness temperature from satellite (a), a poor member (b) and the best member (c) in ensemble, and EDR (d) from the best member. MSSSSIM and maximum EDR near the location of all members in case 4 are shown in (e). Red notations represents the location of Case 4.} \label{fig1} 
\end{figure}

Figure 1e shows that although the members, which we consider good, have relatively high MSSSIM, using MSSSIMs directly as weights still fail to predict turbulence because they are not significantly high, and it will reduce the magnitude of the EDR. At the same time, the spread provided by all members is still needed, so we take the MSSSIM e exponential and then calculate the weighted average.

Figure 2 shows the spatial distribution of the EDR and the probability of turbulence from Case 3. Figures 2c and e show the results after weighted averaging. In order to minimize the apparent unfairness of the reduction of EDR values by unweighted averaging, we took the maximum EDR values for the period around the time of the case. Under these conditions, the high EDR and high probability regions produced by the weighted average are closer to the route. It can be thought that the new method is better for improving the ability to capture turbulence.

\begin{figure}[!h]
\centerline{\includegraphics[width=0.7\textwidth]{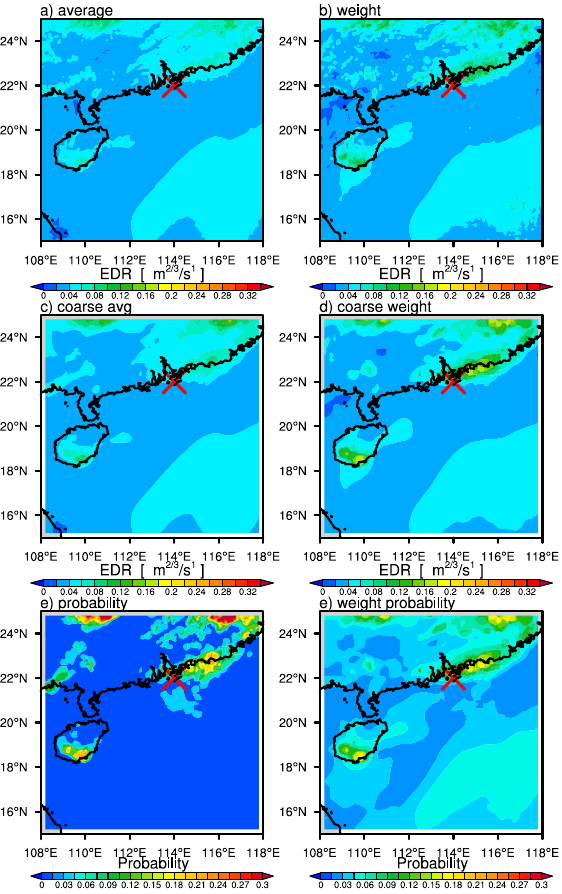}}
\caption{Spatial distribution of EDR and probability of turbulence. a) shows Unweighted average and b) shows weighted average EDR at each grid. c) and d) show same results while the mesh is coarsened. e) and f) show probability of turbulence under coarse mesh. The notation represents the location of the turbulence in Case 3 listed in Table 1.} \label{fig2} 
\end{figure}

\subsection{Statistics}

The performance of the forecast can be represented by a value of the area under the relative operating characteristic (ROC) curve (AUC). It can include the performance in probability of detection (POD) and false alarm rate (FAR). The EDR values are selected within a certain distance around the locations of the observations. For this distance, we calculated the probability density function (PDF) of the distance between the closest cell, which has turbulence and observations which have turbulence. Another similar PDF, about the distance between the closest cell, which has turbulence, and observations which have no turbulence, is also calculated. By multiplying these two PDFs, the distance corresponding to the maximum probability is a certain distance, which can perform best in both POD and FAR. In our results (see supplementary), a coarse cell at a specific distance performs better than a simple square cell. Specifically, the former has significantly higher POD, while FAR only slightly increases. And a simple square cell centered on an airplane performs better than a pre-divided mesh (see supplementary).

The ROC in Fig. 3a can reflect that the weighted average has the highest AUC, while the unweighted average has a lower value, even lower than selecting the best member due to the lower magnitude in some locations where turbulence happens. Selecting the best members is another post-processing strategy, an elite strategy. This elite strategy can definitely have higher values than the weighted average in locations where turbulence happens. It still has a lower value in AUC because a forecast requires spread, and selecting just one member is inappropriate in aviation turbulence. In general, all post-processing methods get high AUC because the ensemble generated from MPAS is effective to capture the turbulence with enough spread. Our new weighting method can more improve the ultimate forecast than other strategies.

\begin{figure}[!h]
\centerline{\includegraphics[width=0.7\textwidth]{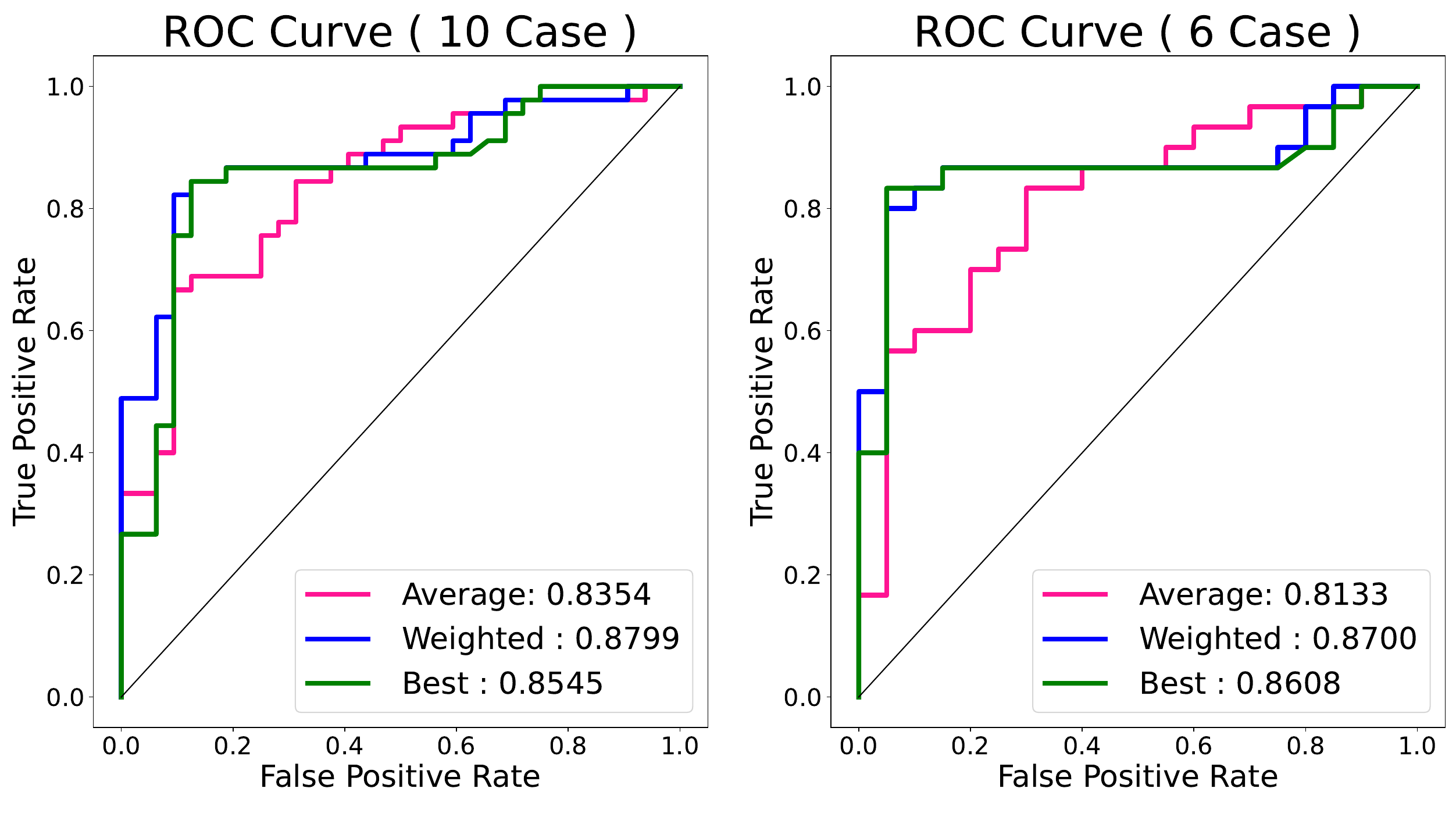}}
\caption{ROC curves from all cases. Curves are constructed based on unweighted average, weighted average and the best member with an observational threshold of $\mathrm{EDR=0.1 m^{2/3} s^{-1}}$. When half of the cells in the coarse cell reach turbulence, the maximum values are selected, and if there is no report, the average value is selected.} \label{fig3} 
\end{figure}

For aviation turbulence, probabilistic forecasts are more meaningful. For a member with 25$\%$ of one coarse cell with turbulence or a maximum EDR greater than 0.22, moderate turbulence is considered to have forecast the turbulence. The probability for this member is recorded as 100$\%$, otherwise it is recorded as 0. These results are weighted with the same weights from MSSSIM to get the final probability. In Figure 4a, a violin represents all probabilities of corresponding observations under certain conditions. The average of weighted probabilities for the observed turbulence is above 60 $\%$, which is apparently higher than the unweighted probability. It has most of the values at a very high magnitude since it has a higher medium at almost 90 $\%$. For the situations without turbulence, both the weighted and unweighted probabilities are around 10-20 $\%$, while the weighted probabilities have lower values. These results show that weighted probabilities perform better in both POD and FAR. 

\begin{figure}[!h]
\centerline{\includegraphics[width=0.7\textwidth]{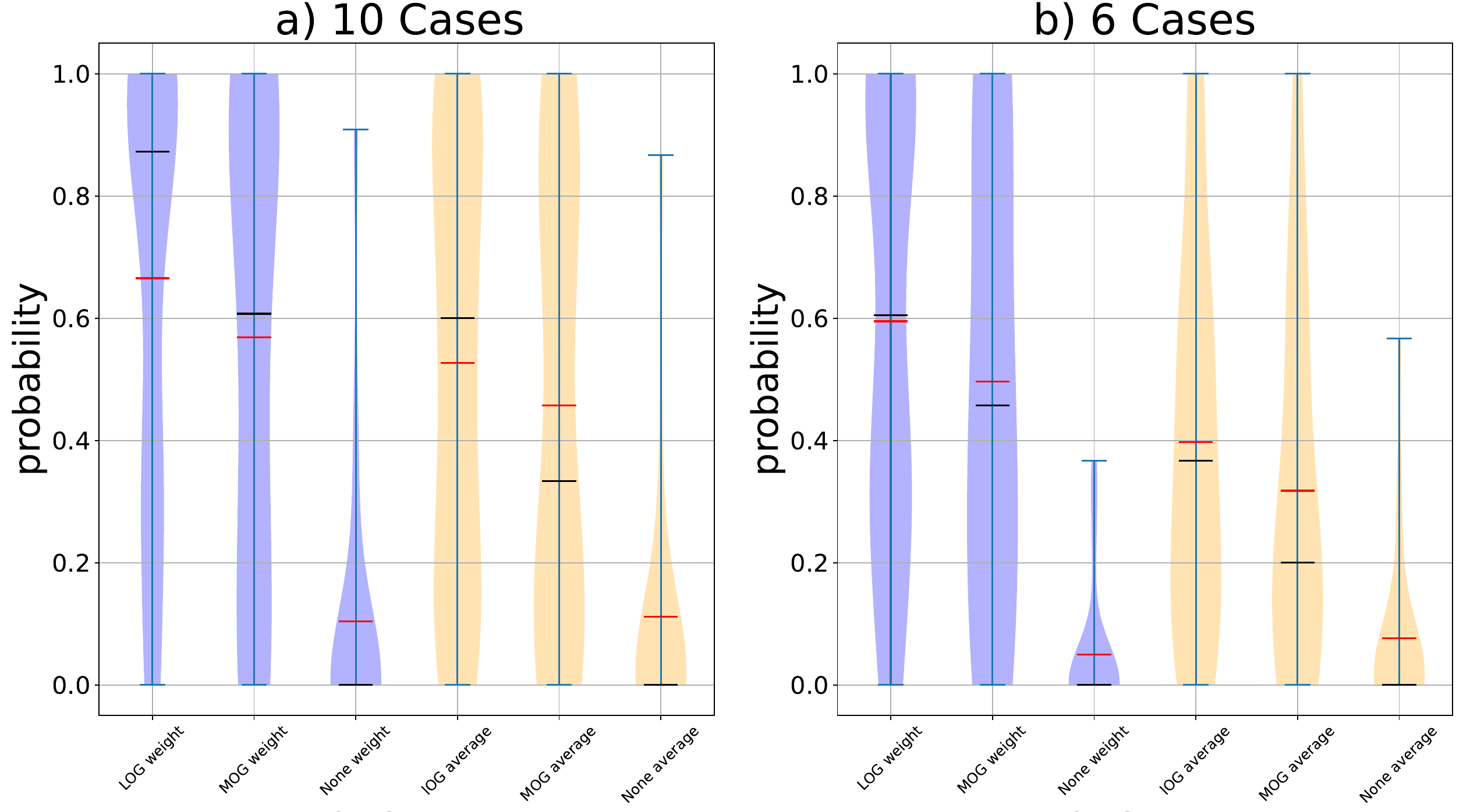}}
\caption{Violin plot of probabilities of turbulence from all cases a) and five adaptive case b). The x-axis represents the corresponding observed turbulent state. The blue violins represent weighted average, while the yellow violins represent unweighted average. Black lines represent the medium of a violin and red lines represent the average of a violin.} \label{fig4} 
\end{figure}

Although, in general, our new weighted method performs better, if we examine each case, we will find that some cases are well suited for this approach, and some are not. The five in these ten cases with a better adaptation to the new method are exhibited in Fig. 3b, which has a significantly higher AUC. This affects our evaluation of the new method in the remaining five cases. Observing these cases reveals the limitations of the new method. For some cases with very low altitudes, such as Case 9, the reliability of the brightness temperatures derived by calculating the physical quantities of the whole atmosphere is limited for turbulence at such low altitudes. Radar-based physical quantities may be more reliable, and we have tested their reliability in Case 5. For Case 7, which has a very complex convection system and is at a low altitude, MSSSIM based on image comparison may not give reliable weights. Therefore, our new method is best suited for cases at medium to high altitudes with a relatively simple convection system.
In Figure 4b, the average probability for the turbulence of the five adaptive cases is lower than the result of all ten cases. After checking the data, we found that in one case, the probability of turbulence in the turbulence region was low, but the EDR value could reach the threshold of turbulence. Therefore, it performs better in AUC. This contradiction also suggests that our evaluation methods need to have diversity.

\section{Conclusions and Discussions}
In this study, we used the MPAS that utilizes a regionally convection-permitting mesh to generate ensemble experiments for ten aviation turbulence incidents near Hong Kong. A new weighting method and neighbourhood verification are developed to post-process the results from ensemble members.

By comparing the similarity between the experiments and the observation, we can obtain the weights for every member and do the weighted average. Due to the correlation between the structure and horizontal distribution of clouds and turbulence \cite{chenPredictingConvectivelyInduced2023}, this method is effective in most of the 10 cases. The locations of weighted turbulence will be closer to the positions of turbulence in the observations.

A round rough cell was used, with a radius that satisfies both the optimal values of POD and FAR for neighbourhood verification. We can predict the EDR or the probability of turbulence along the route. The weighted average has the highest AUC than the elite strategy and unweighted average. It also performs better in probability forecast.

Although some statistical methods are widely used to evaluate the skill of the post-processing methods, they have some drawbacks, specifically in aviation turbulence. For example, in Case 2, only one point in its observation data has turbulence, while the rest had zero turbulence. None of the members in our ensemble captured the turbulence at this point. Therefore, it performs well on FAR and contributes to the increase of AUC from both weighted and unweighted averages. However, it is a bad forecast. In a comparison of the distribution of turbulence probabilities, the weighted average still has a higher POD and lower FAR than the unweighted average. This more realistic forecasting method still proves that weighted averaging has a better performance.

Obviously, this weighting method that relies on brightness temperature will be affected by the strength of the correlation between turbulence and convection. In some low-altitude cases, the performance may slightly decrease, as we distinguished five cases with strong and weak adaptability in 10 cases. However, this does not mean that weighting methods are necessarily weaker than unweighted averages in this condition. Their performance in predicting EDR and turbulence probabilities is relatively close, as they can still filter out members with similar environmental conditions and observations. Finally, cases in this analysis only include a duration of about 1 hour. Comparisons from different time points are necessary along the entire route.
%
%

\section*{Open Research Section}
The ERA5 hourly data in different levels\cite{bellERA5GlobalReanalysis2021} can be downloaded on \url{https://cds.climate.copernicus.eu/cdsapp#!/dataset/10.24381/cds.bd0915c6?tab=overview}. 

\acknowledgments
The project is part of the Aviation Research and Development Project Phase 2 (AvRDP2), supported by World Meteorological Organization. 
The authors thank HKUST Fok Ying Tung Research Institute and National Supercomputing Center in Guangzhou Nansha sub-center for providing high performance computational resources.

%
%

\bibliography{lib}

@techreport{chenPredictingConvectivelyInduced2023,
  type = {Preprint},
  title = {Predicting {{Convectively Induced Turbulence With Regionally Convection-Permitting Simulations}}},
  author = {Chen, Haoming and Sr., Christy and Leung, Yan-Yu and Cheung, Ping and Liu, Haolin and Chan, Sai Tick and Shi, Xiaoming},
  year = {2023},
  month = dec,
  institution = {{Preprints}},
  doi = {10.22541/essoar.170289993.30504942/v1}
}

@article{sharmanPredictionEnergyDissipation2017,
  title = {Prediction of {{Energy Dissipation Rates}} for {{Aviation Turbulence}}. {{Part I}}: {{Forecasting Nonconvective Turbulence}}},
  author = {Sharman, R. D. and Pearson, J. M.},
  year = {2017},
  month = feb,
  journal = {Journal of Applied Meteorology and Climatology},
  volume = {56},
  number = {2},
  pages = {317--337},
  issn = {1558-8424, 1558-8432},
  doi = {10.1175/JAMC-D-16-0205.1}
}

@article{leeEvaluationMultimodelBasedEnsemble2020,
  title = {Evaluation of {{Multimodel-Based Ensemble Forecasts}} for {{Clear-Air Turbulence}}},
  author = {Lee, Dan-Bi and Chun, Hye-Yeong and Kim, Jung-Hoon},
  year = {2020},
  month = apr,
  journal = {Weather and Forecasting},
  volume = {35},
  number = {2},
  pages = {507--521},
  publisher = {{American Meteorological Society}},
  issn = {1520-0434, 0882-8156},
  doi = {10.1175/WAF-D-19-0155.1}
}

@article{kimCombinedWindsTurbulence2015,
  title = {Combined {{Winds}} and {{Turbulence Prediction System}} for {{Automated Air-Traffic Management Applications}}},
  author = {Kim, Jung-Hoon and Chan, William N. and Sridhar, Banavar and Sharman, Robert D.},
  year = {2015},
  month = apr,
  journal = {Journal of Applied Meteorology and Climatology},
  volume = {54},
  number = {4},
  pages = {766--784},
  publisher = {{American Meteorological Society}},
  issn = {1558-8424, 1558-8432},
  doi = {10.1175/JAMC-D-14-0216.1}
}

@article{sharmanIntegratedApproachMid2006,
  title = {An {{Integrated Approach}} to {{Mid-}} and {{Upper-Level Turbulence Forecasting}}},
  author = {Sharman, R. and Tebaldi, C. and Wiener, G. and Wolff, J.},
  year = {2006},
  month = jun,
  journal = {Weather and Forecasting},
  volume = {21},
  number = {3},
  pages = {268--287},
  issn = {1520-0434, 0882-8156},
  doi = {10.1175/WAF924.1}
}

@article{raynaudApplicationBayesianWeighting2015,
  title = {Application of a {{Bayesian}} Weighting for Short-Range Lagged Ensemble Forecasting at the Convective Scale},
  author = {Raynaud, Laure and Pannekoucke, Olivier and Arbogast, Philippe and Bouttier, Fran{\c c}ois},
  year = {2015},
  journal = {Quarterly Journal of the Royal Meteorological Society},
  volume = {141},
  number = {687},
  pages = {459--468},
  issn = {1477-870X},
  doi = {10.1002/qj.2366}
}

@article{munoz-esparzaLowLevelTurbulenceForecasting2018,
  title = {Toward {{Low-Level Turbulence Forecasting}} at {{Eddy-Resolving Scales}}},
  author = {{Mu{\~n}oz-Esparza}, Domingo and Sharman, Robert and Sauer, Jeremy and Kosovi{\'c}, Branko},
  year = {2018},
  journal = {Geophysical Research Letters},
  volume = {45},
  number = {16},
  pages = {8655--8664},
  issn = {1944-8007},
  doi = {10.1029/2018GL078642}
}

@article{ebertNeighborhoodVerificationStrategy2009,
  title = {Neighborhood {{Verification}}: {{A Strategy}} for {{Rewarding Close Forecasts}}},
  author = {Ebert, Elizabeth E.},
  year = {2009},
  month = dec,
  journal = {Weather and Forecasting},
  volume = {24},
  number = {6},
  pages = {1498--1510},
  publisher = {{American Meteorological Society}},
  issn = {1520-0434, 0882-8156},
  doi = {10.1175/2009WAF2222251.1}
}

@article{skamarockMultiscaleNonhydrostaticAtmospheric2012,
  title = {A {{Multiscale Nonhydrostatic Atmospheric Model Using Centroidal Voronoi Tesselations}} and {{C-Grid Staggering}}},
  author = {Skamarock, William C. and Klemp, Joseph B. and Duda, Michael G. and Fowler, Laura D. and Park, Sang-Hun and Ringler, Todd D.},
  year = {2012},
  month = sep,
  journal = {Monthly Weather Review},
  volume = {140},
  number = {9},
  pages = {3090--3105},
  issn = {0027-0644, 1520-0493},
  doi = {10.1175/MWR-D-11-00215.1}
}

@article{takacsUsingSituEddy2005,
  title = {Using in Situ Eddy Dissipation Rate ({{EDR}}) Observations for Turbulence Forecast Verification},
  author = {Takacs, Agnes and Holland, Lacey and Hueftle, Robert and Brown, Barbara and Holmes, Anne},
  year = {2005},
  month = jan
}

@article{porsonExtremeRainfallSensitivity2019,
  title = {Extreme Rainfall Sensitivity in Convective-scale Ensemble Modelling over {{Singapore}}},
  author = {Porson, Aurore N. and Hagelin, Susanna and Boyd, Douglas F.A. and Roberts, Nigel M. and North, Rachel and Webster, Stuart and Lo, Jeff Chun-Fung},
  year = {2019},
  month = oct,
  journal = {Quarterly Journal of the Royal Meteorological Society},
  volume = {145},
  number = {724},
  pages = {3004--3022},
  issn = {0035-9009, 1477-870X},
  doi = {10.1002/qj.3601}
}

@article{bellERA5GlobalReanalysis2021,
  title = {The {{ERA5}} Global Reanalysis: {{Preliminary}} Extension to 1950},
  author = {Bell, Bill and Hersbach, Hans and Simmons, Adrian and Berrisford, Paul and Dahlgren, Per and Hor{\'a}nyi, Andr{\'a}s and {Mu{\~n}oz-Sabater}, Joaqu{\'i}n and Nicolas, Julien and Radu, Raluca and Schepers, Dinand and Soci, Cornel and Villaume, Sebastien and Bidlot, Jean-Raymond and Haimberger, Leo and Woollen, Jack and Buontempo, Carlo and Th{\'e}paut, Jean-No{\"e}l},
  year = {2021},
  journal = {Quarterly Journal of the Royal Meteorological Society},
  volume = {147},
  number = {741},
  pages = {4186--4227},
  issn = {1477-870X},
  doi = {10.1002/qj.4174}
}

@article{grellScaleAerosolAware2014,
  title = {A Scale and Aerosol Aware Stochastic Convective Parameterization for Weather and Air Quality Modeling},
  author = {Grell, G. A. and Freitas, S. R.},
  year = {2014},
  month = may,
  journal = {Atmospheric Chemistry and Physics},
  volume = {14},
  number = {10},
  pages = {5233--5250},
  publisher = {{Copernicus GmbH}},
  issn = {1680-7316},
  doi = {10.5194/acp-14-5233-2014}
}

@article{thompsonExplicitForecastsWinter2008,
  title = {Explicit {{Forecasts}} of {{Winter Precipitation Using}} an {{Improved Bulk Microphysics Scheme}}. {{Part II}}: {{Implementation}} of a {{New Snow Parameterization}}},
  author = {Thompson, Gregory and Field, Paul R. and Rasmussen, Roy M. and Hall, William D.},
  year = {2008},
  month = dec,
  journal = {Monthly Weather Review},
  volume = {136},
  number = {12},
  pages = {5095--5115},
  issn = {1520-0493, 0027-0644},
  doi = {10.1175/2008MWR2387.1}
}

@article{hongWRFSingleMoment2006,
  title = {The {{WRF}} Single Moment Microphysics Scheme ({{WSM}})},
  author = {Hong, Song-You and Kim, Ju-hye and Lim, Jeong-ock and Dudhia, Jimy},
  year = {2006},
  month = mar,
  journal = {Journal of the Korean Meteorological Society},
  volume = {42},
  pages = {129--151}
}

@article{hongNewStableBoundarylayer2010,
  title = {A New Stable Boundary-Layer Mixing Scheme and Its Impact on the Simulated {{East Asian}} Summer Monsoon},
  author = {Hong, Song-You},
  year = {2010},
  month = jul,
  journal = {Quarterly Journal of the Royal Meteorological Society},
  volume = {136},
  number = {651},
  pages = {1481--1496},
  issn = {00359009},
  doi = {10.1002/qj.665}
}

@article{nakanishiDevelopmentImprovedTurbulence2009,
  title = {Development of an {{Improved Turbulence Closure Model}} for the {{Atmospheric Boundary Layer}}},
  author = {Nakanishi, Mikio and Niino, Hiroshi},
  year = {2009},
  journal = {Journal of the Meteorological Society of Japan. Ser. II},
  volume = {87},
  number = {5},
  pages = {895--912},
  doi = {10.2151/jmsj.87.895}
}

@article{chenCouplingAdvancedLand2001,
  title = {Coupling an {{Advanced Land Surface}}{\textendash}{{Hydrology Model}} with the {{Penn State}}{\textendash}{{NCAR MM5 Modeling System}}. {{Part I}}: {{Model Implementation}} and {{Sensitivity}}},
  author = {Chen, Fei and Dudhia, Jimy},
  year = {2001},
  month = apr,
  journal = {Monthly Weather Review},
  volume = {129},
  number = {4},
  pages = {569--585},
  issn = {0027-0644, 1520-0493},
  doi = {10.1175/1520-0493(2001)129<0569:CAALSH>2.0.CO;2}
}

@article{mlawerRadiativeTransferInhomogeneous1997,
  title = {Radiative Transfer for Inhomogeneous Atmospheres: {{RRTM}}, a Validated Correlated-k Model for the Longwave},
  author = {Mlawer, Eli J. and Taubman, Steven J. and Brown, Patrick D. and Iacono, Michael J. and Clough, Shepard A.},
  year = {1997},
  month = jul,
  journal = {Journal of Geophysical Research: Atmospheres},
  volume = {102},
  number = {D14},
  pages = {16663--16682},
  issn = {01480227},
  doi = {10.1029/97JD00237}
}

@article{iaconoImpactImprovedLongwave2000,
  title = {Impact of an Improved Longwave Radiation Model, {{RRTM}}, on the Energy Budget and Thermodynamic Properties of the {{NCAR}} Community Climate Model, {{CCM3}}},
  author = {Iacono, Michael J. and Mlawer, Eli J. and Clough, Shepard A. and Morcrette, Jean-Jacques},
  year = {2000},
  month = jun,
  journal = {Journal of Geophysical Research: Atmospheres},
  volume = {105},
  number = {D11},
  pages = {14873--14890},
  issn = {01480227},
  doi = {10.1029/2000JD900091}
}

@article{chowExplicitFilteringReconstruction2005,
  title = {Explicit {{Filtering}} and {{Reconstruction Turbulence Modeling}} for {{Large-Eddy Simulation}} of {{Neutral Boundary Layer Flow}}},
  author = {Chow, Fotini Katopodes and Street, Robert L. and Xue, Ming and Ferziger, Joel H.},
  year = {2005},
  month = jul,
  journal = {Journal of the Atmospheric Sciences},
  volume = {62},
  number = {7},
  pages = {2058--2077},
  issn = {1520-0469, 0022-4928},
  doi = {10.1175/JAS3456.1}
}

@article{schumannSubgridLengthscalesLargeeddy1991,
  title = {Subgrid Length-Scales for Large-Eddy Simulation of Stratified Turbulence},
  author = {Schumann, Ulrich},
  year = {1991},
  month = aug,
  journal = {Theoretical and Computational Fluid Dynamics},
  volume = {2},
  number = {5},
  pages = {279--290},
  issn = {1432-2250},
  doi = {10.1007/BF00271468}
}

\end{document}